\documentclass[11pt,letterpaper]{article}

\usepackage[margin=1in]{geometry}
\usepackage[T1]{fontenc}
\usepackage{lmodern}
\usepackage{microtype}
\usepackage{amsmath,booktabs,graphicx,placeins,tabularx}
\usepackage[font=small]{caption}
\usepackage[numbers,sort&compress]{natbib}
\usepackage[hidelinks]{hyperref}
\graphicspath{{figures/}}

\title{Wavelength-addressable spontaneous symmetry breaking in an integrated silicon microring circuit}
\author{%
  Ruqi Shi\textsuperscript{1,*}, Geza Kurczveil\textsuperscript{2},
  Thomas Van Vaerenbergh\textsuperscript{3}, and Peter Bienstman\textsuperscript{1}\\[0.6em]
  \small\textsuperscript{1}Photonics Research Group, Ghent University-imec,\\
  \small Technologiepark-Zwijnaarde 126, Ghent, Belgium\\
  \small\textsuperscript{2}Hewlett Packard Labs, Hewlett Packard Enterprise,\\
  \small Milpitas, California 95035, USA\\
  \small\textsuperscript{3}Hewlett Packard Labs, Hermeslaan 1a, 1831 Diegem, Belgium\\[0.3em]
  \small\textsuperscript{*}\href{mailto:ruqi.shi@ugent.be}{ruqi.shi@ugent.be}
}
\date{}

\begin{document}
\maketitle

\begin{abstract}
Spontaneous symmetry breaking (SSB) has emerged as a mechanism for analog and probabilistic computing, including coherent Ising machines and random-number generation. Practical computing elements, however, require a chip-scale platform that combines low power with electrical configurability. Here we experimentally demonstrate controllable SSB in coupled nonlinear silicon microrings integrated as six wavelength-addressable pairs on shared bus waveguides. We measure a minimum steady-state on-chip SSB onset of approximately \(2.1\,\mathrm{mW}\). An automatic calibration and optimization routine aligns the resonances and sets integrated phase shifters for excitation, imbalance compensation, and readout. SSB is demonstrated sequentially in two spectrally distinct resonator pairs. We propose this architecture as a power-efficient, readout-friendly, electrically configurable SSB node for probabilistic photonic hardware.
\end{abstract}

\section{Introduction}

Spontaneous symmetry breaking (SSB) occurs when a symmetrically driven nonlinear system loses the stability of its symmetric state. In binary photonic implementations, this mechanism converts optical fluctuations into two distinguishable states. Such binary optical states have been exploited for physical random-number generation~\cite{marandi2012random,okawachi2016quantum,lit_quinn2023random}, provide the spin encoding of coherent Ising machines~\cite{wang2013coherent,marandi2014network,inagaki2016coherent,mcmahon2016fully}, and, with an appropriate output projection, can support nonlinear switching and latching~\cite{rah2024demonstration}. An integrated SSB element therefore requires a nonlinear bifurcation with controllable state preparation, bias compensation, readout, and repeatability.

Photonic SSB has been realized in propagation direction, polarization, frequency, and spatial localization~\cite{delbino2017symmetry,zhang2025integrated,coen2024nonlinear,lit_quinn2026ising,lit_trinchao2026color}. Table~\ref{tab:ssb_comparison} summarizes representative implementations and their reported onset powers. This work addresses spatial SSB, in which the two states are distinguished by localization between coupled resonators. Passive coupled-cavity switching through a Kerr-induced pitchfork was proposed by Maes \emph{et al.}~\cite{lit_maes2006switching,lit_maes2008fano}, and localization has since been observed in coupled photonic-crystal nanolasers and nanocavities~\cite{lit_hamel2015mirror,garbin2022spontaneous} and in twin Kerr resonators~\cite{lit_ghosh2023fourfield,lit_pal2024twin}. Wavelength-division multiplexing (WDM) can extend this approach across spectral channels, with programmable excitation, imbalance compensation, and readout for each resonator pair.

\begin{table}[!htbp]
\centering
\footnotesize
\setlength{\tabcolsep}{3pt}
\caption{Representative photonic SSB implementations and reported experimental onset powers.}
\label{tab:ssb_comparison}
\begin{tabularx}{\linewidth}{>{\hsize=1.48\hsize\raggedright\arraybackslash}X>{\hsize=0.85\hsize\raggedright\arraybackslash}X>{\hsize=0.87\hsize\raggedright\arraybackslash}X>{\hsize=0.80\hsize\raggedright\arraybackslash}X}
\toprule
Implementation / platform & Broken-state variable & Nonlinearity & Reported onset \\
\midrule
Coupled photonic-crystal cavities, Fano resonators (theory)~\cite{lit_maes2006switching,lit_maes2008fano} & Cavity localization & Kerr & --- \\
\addlinespace[2pt]
Coupled photonic-crystal nanocavities (InP)~\cite{garbin2022spontaneous} & Cavity localization & Carrier-induced & --- \\
\addlinespace[2pt]
Bidirectional rings: silica microrod~\cite{delbino2017symmetry}, $\mathrm{Si_3N_4}$ chip~\cite{zhang2025integrated} & CW / CCW direction & Kerr & $\approx3.9\,\mathrm{mW}$~\cite{zhang2025integrated} \\
\addlinespace[2pt]
Polarization SSB, Kerr ring (fiber)~\cite{coen2024nonlinear,lit_quinn2026ising} & Polarization& Kerr & --- \\
\addlinespace[2pt]
Color SSB, Kerr microring ($\mathrm{Si_3N_4}$)~\cite{lit_trinchao2026color} & Resonant-mode frequency & Kerr & $\approx19\,\mathrm{mW}$ (extrap.) \\
\addlinespace[2pt]
Feedback-loop microrings ($\mathrm{Si_3N_4}$)~\cite{rah2024demonstration} & Local-ring field & Kerr & $\approx40\,\mathrm{mW}$~\cite{rah2024demonstration} \\
\addlinespace[2pt]
Directly coupled microrings (SOI; \textbf{this work}) & Cavity localization & Thermo-optic (measured); thermo-optic, FCD, or Kerr in principle & $\approx2.1\,\mathrm{mW}$ \\
\bottomrule
\end{tabularx}
\end{table}

Here we address these requirements with a programmable circuit of six wavelength-addressable pairs of directly coupled microrings on a silicon-on-insulator platform with a 220-nm-thick silicon device layer, sharing common bus waveguides. Integrated phase shifters configure the driven supermode, compensate static fabrication imbalance, align the resonances, and select an intensity-only readout. With suitable drive conditions, the circuit could in principle support SSB driven by free-carrier dispersion (FCD) or the Kerr effect. At the low on-chip input powers used here, these nonlinearities were too weak to drive SSB. The slow power sweeps allowed the rings to reach thermal steady state, where the observed SSB was thermo-optic. We measure a minimum on-chip SSB onset of approximately \(2.1\,\mathrm{mW}\), operate two pairs sequentially, and repeatedly drive the circuit across the onset to access both localized states, distinguished by intensity alone. Although demonstrated in silicon, the architecture is compatible with other material platforms and non-volatile phase shifters.

The remainder of this paper first introduces the coupled-ring model and its bifurcation conditions, then describes the programmable excitation, compensation, and readout circuit. Next, we present the slow power-sweep measurements and repeated state-selection data.

\section{Coupled nonlinear ring resonator model}
\label{sec: cnrmodel}

\begin{figure}[!htb]
  \centering
  \includegraphics[width=\textwidth]{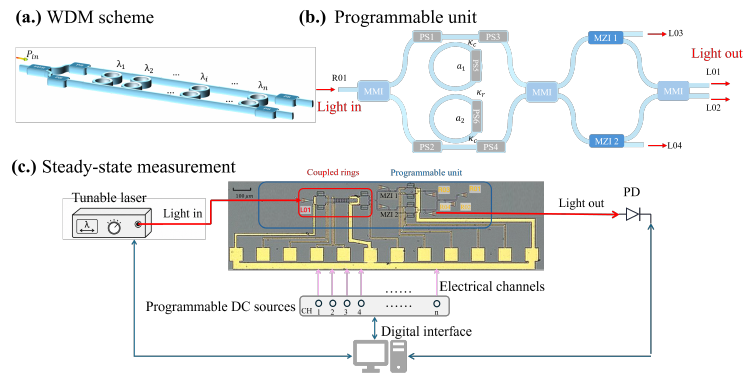}
  \caption{Schematic of the symmetry-breaking architecture and its experimental implementation. (a)  WDM-compatible scheme in which a $1\times2$ multimode interferometer (MMI) excites $n$ directly coupled nonlinear microring pairs with pair-specific resonance wavelengths $\lambda_1,\ldots,\lambda_n$. (b) Programmable single-pair unit containing the cavity fields $a_1$ and $a_2$, bus--ring field-decay rate $\kappa_c=1/\tau_c$, direct inter-ring coupling rate $\kappa_r$ , phase shifters (PSs, labelled PS1--PS6), and the Mach--Zehnder interferometer (MZI)/MMI readout network. (c) Microscope image of the fabricated circuit within the steady-state measurement setup. The red box identifies the wavelength-multiplexed coupled-ring array illustrated in (a), whereas the blue box outlines the complete programmable unit shown in (b). A tunable laser supplies the optical input, programmable direct-current (DC) sources address the electrical channels, and a photodetector (PD) measures the selected output under computer control.}
  \label{fig:symmetry-breaking_schematic}
\end{figure}

The device is a cascade of $n$ directly coupled microring pairs sharing two bus waveguides (Fig.~\ref{fig:symmetry-breaking_schematic}a). The circumference of each racetrack pair differs slightly from its neighbors, giving pair-specific resonances $\lambda_i$ that serve as WDM channels. For each pair, the two rings are designed to be identical. The circuit integrates six tunable phase shifters to control the conditions for SSB and configure the readout of the resulting states (Fig.~\ref{fig:symmetry-breaking_schematic}b). PS1 and PS2 set the relative phase of the two ring drives. PS5 and PS6 tune the resonance mismatch and common resonance shift, and PS3 and PS4 set the readout projection. In the rest of the paper, we model a single isolated pair with balanced excitation, which applies to each channel since the pair resonances are well separated. The total on-chip input power $P_{\mathrm{chip}}$ is split equally, $P_{\mathrm{arm}}=P_{\mathrm{chip}}/2$.

\subsection{Rate equations and onset power}
\label{sec:SB_con}
\label{sec:rate-equations}

Using temporal coupled-mode theory~\cite{suh2004temporal,christopoulos2024temporal,van2012simplified}, we describe identical coupled rings with a thermo-optic nonlinearity driven by linear absorption, which dominates in our steady-state experiments. For equal drive amplitudes $\sqrt{p}$, the cavity fields $a_{1,2}$ and thermo-optic resonance shifts $\Theta_{1,2}$ obey
\begin{align}
\frac{da_{1,2}}{d\tau}
&=
  \left[\mathrm{i}\left(-\delta-\Theta_{1,2}\right)-1\right]a_{1,2}
  +\mathrm{i}\sqrt{p}
  +\mathrm{i}K a_{2,1},
  \label{eq:a_dot}
  \\[6pt]
\frac{d\Theta_{1,2}}{d\tau}
&=
  \frac{\tau_{\mathrm{ph}}}{\tau_{\mathrm{th}}}
  \left(-\Theta_{1,2}+|a_{1,2}|^2\right).
\label{eq:Theta_dot}
\end{align}
Here, time is normalized to the loaded field-amplitude decay time, $\tau=t/\tau_{\mathrm{ph}}$, and $\tau_{\mathrm{th}}$ is the thermal relaxation time. Frequencies are normalized to the loaded field decay rate $1/\tau_{\mathrm{ph}}$: $\delta=(\omega_L-\omega_r)\tau_{\mathrm{ph}}$ is the laser detuning from the cold resonance $\omega_r$, $\Theta_j=-\Delta\omega_{\mathrm{th},j}\tau_{\mathrm{ph}}$ is the thermo-optic redshift, with $\Delta\omega_{\mathrm{th},j}$ the signed resonance shift from $\omega_r$, and $|K|=|\kappa_r|\tau_{\mathrm{ph}}$ is set by the inter-ring coupling rate $\kappa_r$. The fields $a_j$ are referenced to the local drive phase, so both rings are driven by $+\sqrt{p}$ and a $\pi$ drive phase is absorbed into the sign of $K$: $K=+|K|$ ($K=-|K|$) for in-phase (out-of-phase) drive at fixed $\kappa_r$ (Sec.~\ref{sec:phase-programmable-coupling}). Amplitudes and powers are normalized to the thermal characteristic power $P_0^{\mathrm{th}}$ (calibrated in Appendix~\ref{app:parameter-extraction}), with $a_j=\widetilde a_j/\sqrt{P_0^{\mathrm{th}}\tau_{\mathrm{ph}}}$, where $|\widetilde a_j|^2$ is the energy stored in ring~$j$, and $p=P_{\mathrm{chip}}/[(1+k)P_0^{\mathrm{th}}]$ is the normalized total on-chip input power, with $k=\tau_c/\tau_l$ the ratio of the bus-coupling to intrinsic field-amplitude decay times. This normalization simplifies the absorption, thermo-optic coefficient and thermal impedance into the single scale $P_0^{\mathrm{th}}$, so the dynamics depend only on $\delta$, $K$, $p$ and $\tau_{\mathrm{ph}}/\tau_{\mathrm{th}}$.

These equations are invariant under ring exchange $\mathcal{P}:(a_1,a_2,\Theta_1,\Theta_2)\mapsto(a_2,a_1,\Theta_2,\Theta_1)$, the $Z_2$ symmetry. The symmetric state $a_1=a_2$, $\Theta_1=\Theta_2$ can lose stability through a pitchfork bifurcation, producing an exchange-related pair of states in which the energy is stored mainly in one ring. At steady state, Eq.~\eqref{eq:Theta_dot} gives $\Theta_j=|a_j|^2$. On the symmetric branch $a_1=a_2=a$, substituting $\Theta_1=\Theta_2=A=|a|^2$ into Eq.~\eqref{eq:a_dot} with $da/d\tau=0$ gives $[1+\mathrm{i}(\delta-K+A)]a=\mathrm{i}\sqrt{p}$.

Direct coupling splits the degenerate resonances into the physical symmetric (S) and antisymmetric (AS) supermodes, with effective detunings $\delta-|K|$ and $\delta+|K|$, respectively. In the drive-referenced frame we use $a_\pm=(a_1\pm a_2)/\sqrt{2}$ with linear detunings
\begin{equation}
    \delta_\pm=\delta\mp K .
\end{equation}
For $K=+|K|$, $a_+$ and $a_-$ are the S and AS supermodes; for $K=-|K|$ they are the AS and S supermodes, respectively. The symmetric branch $a_1=a_2$ lives in $a_+$, and $a_-$ is the symmetry-breaking perturbation. The symmetric-branch input--output relation is
\begin{equation}
    p=A\left[1+(\delta_++A)^2\right],
\end{equation}
and factorizing the steady-state equations gives the pitchfork existence condition
\begin{equation}
    \delta_-<-\sqrt{3}.
    \label{eq:pf_existence}
\end{equation}
The first pitchfork occurs at the lower-energy root $A_{\mathrm{PF},-}=(-2\delta_--s)/3$, with $s=\sqrt{\delta_-^2-3}$. Using $\delta_+=\delta_--2K$, the power at this pitchfork is
\begin{equation}
    p_{\mathrm{PF}}(\delta,K)
    =\frac{-2\delta_--s}{3}
    \left[1+\left(\frac{\delta_--s}{3}-2K\right)^2\right].
    \label{eq:p_pf_curve}
\end{equation}
A power-sweep threshold depends on the stability and folds of the branch the system follows. Appendix~\ref{app:model-onset} derives the pitchfork condition and the minimum first-pitchfork power over detuning.

\subsection{Continuation analysis of steady states}
\begin{figure}[!htb]
  \centering
  \includegraphics[width=\textwidth]{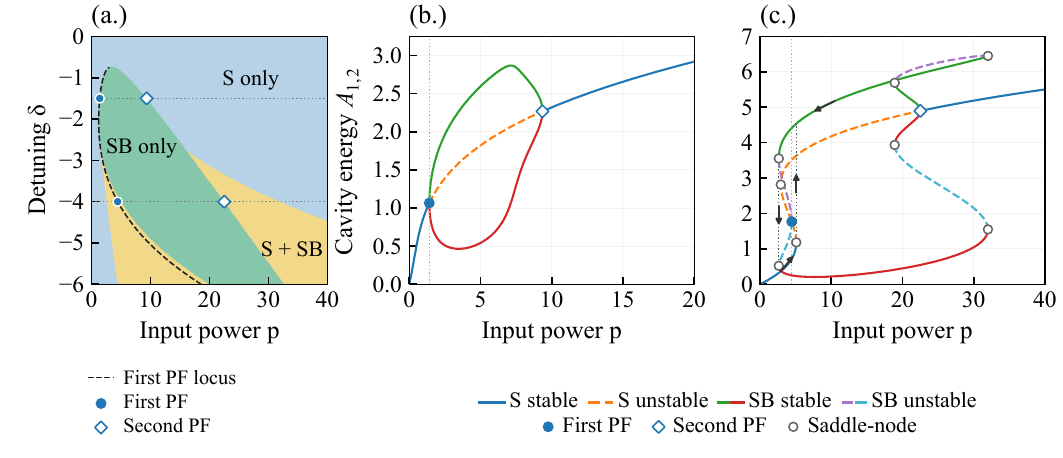}
  \caption{Bifurcation analysis for $K=-1$. PF denotes pitchfork bifurcation; S and SB denote symmetry-preserving and symmetry-broken equilibria, respectively. (a) Stable-attractor map in the normalized on-chip $(p,\delta)$ plane. Blue, green, and yellow denote S only, SB only, and S~+~SB coexistence; the dashed curve is the first-PF locus. (b) Detuning cut at $\delta=-1.5$, showing supercritical SSB. (c) Detuning cut at $\delta=-4$, showing subcritical SSB. The first PF ($p=4.45$) lies on an unstable S branch. Upward and downward sweeps switch at the S fold ($p=5.09$) and SB fold ($p=2.63$), respectively. Arrows indicate sweep direction; grey connectors indicate the jumps.}
  \label{fig:p_delta_kappa}
\end{figure}

We use numerical continuation to classify all symmetric and asymmetric equilibria by stability under the thermal-optical dynamics. Figure~\ref{fig:p_delta_kappa}a maps the stable equilibria in the $(p,\delta)$ plane for $K=-1$ as a representative example: S has a stable symmetric equilibrium only, SB a stable asymmetric pair only, and S~+~SB both. The dashed curve is Eq.~\eqref{eq:p_pf_curve}. Panels b and c show two representative cuts of detunings.

At $\delta=-1.5$ (Fig.~\ref{fig:p_delta_kappa}b) the first pitchfork is a supercritical destabilization of the stable symmetric state, giving a continuous onset. At $\delta=-4$ (Fig.~\ref{fig:p_delta_kappa}c) the first pitchfork is a subcritical destabilization, which lies on an already unstable symmetric branch, so it does not switch the system when reached during power ramping up. On an upward sweep the symmetric state persists until its saddle node at $p=5.09$, after which a perturbed trajectory selects an asymmetric state; on the return sweep that branch persists down to its fold at $p=2.63$, producing hysteresis. At fixed inter-ring coupling, the detuning determines whether the sweep is continuous or hysteretic.

\subsection{Programmable circuit}

The analysis above assumes identical rings and balanced excitation, conditions that a fabricated device cannot meet exactly. To make the circuit usable despite these deviations, we integrate thermo-optic phase shifters that set the relative excitation of the supermodes and tune the ring resonances. We first show how they control the supermode excitation, and then how they compensate for fabrication imperfections.

\paragraph{Phase-controlled supermode excitation.}
\label{sec:phase-programmable-coupling}
PS1 and PS2 set the relative drive phase $\Delta\phi=\phi_2-\phi_1$ between the two equal-amplitude ring drives. In the drive-referenced frame this appears as the effective coupling
\begin{equation}
    K_{\mathrm{eff}}=K_{12}=|K|e^{i\Delta\phi},
    \qquad
    K_{21}=K_{\mathrm{eff}}^{*},
    \label{eq:effective_phase_coupling}
\end{equation}
and the S and AS supermodes receive the drive powers $2p\cos^2(\Delta\phi/2)$ and $2p\sin^2(\Delta\phi/2)$. In-phase drive ($\Delta\phi=0$) selects the S mode ($K=+|K|$), and out-of-phase drive ($\Delta\phi=\pi$) selects the AS mode ($K=-|K|$). Either drive phase admits a pitchfork when the laser is sufficiently red-detuned from the undriven cold supermode (Eq.~\eqref{eq:pf_existence}). At the same detuning from that mode, AS excitation places the laser closer to the thermally shifted resonance of the driven mode at the pitchfork, reducing the required input power (Eq.~\eqref{eq:p_pf_curve}). We therefore use AS excitation in the experiment.

\begin{figure}[!htb]
  \centering
  \includegraphics[width=\textwidth]{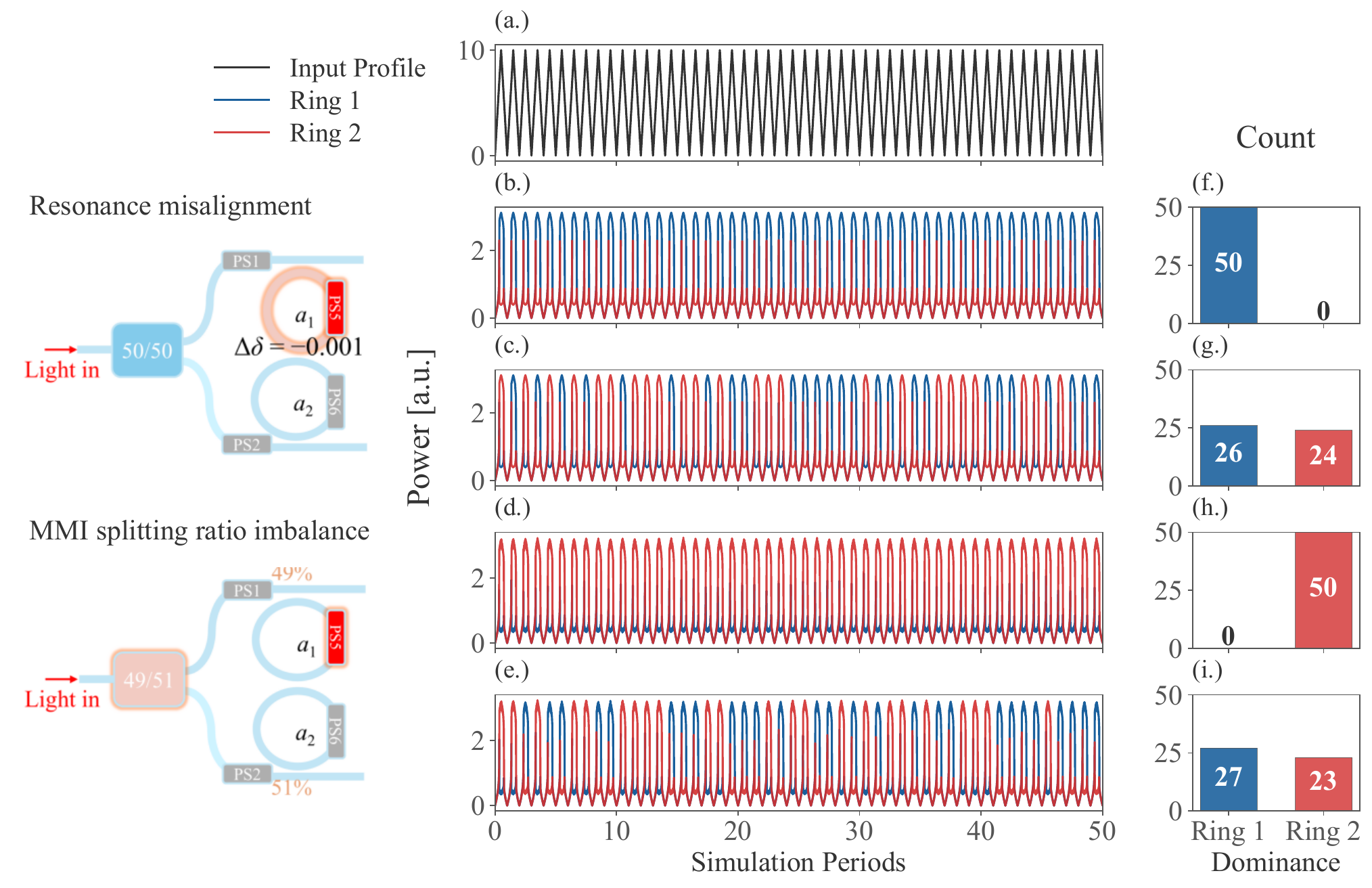}
  \caption{
    Time-domain circuit simulations of cavity power under fabrication non-idealities. The left column illustrates resonance misalignment (top) and MMI splitting imbalance (bottom). The simulations use $\delta=-3.5$ and $K=-1$, with random seed $1234$ and wiener noise coefficient $0.02$.
    (a)~The dimensionless drive power $P_{\mathrm{in}}$ before the input splitter peaks at $P_{\mathrm{in},\max}=10$, corresponding to $p=5$ for balanced excitation at $k=1$. The drive completes 50 triangular cycles, each with a rise and fall of $2000\tau_{\mathrm{th}}$.
    (b)--(e)~Cavity powers in Ring~1 (blue) and Ring~2 (red). Panel (b) sets a resonance mismatch of $\Delta\delta=-0.001$, and (c) corrects it with PS5. In (d), the input MMI supplies 49\% of the power to Ring~1 and 51\% to Ring~2. Panel (e) uses the same split with a compensating resonance offset of $\Delta\delta=-0.032$. 
    (f)--(i)~The Ring~1 and Ring~2 dominance counts are 50 and 0 in (f), 26 and 24 in (g), 0 and 50 in (h), and 27 and 23 in (i). Each panel reports 50 drive cycles from one simulation.
  }
  \label{fig:imperfect}
\end{figure}

\paragraph{Compensation for fabrication imperfections.}\label{sec:imperfect}
The PS5--PS6 pair compensates the resonance mismatch, and a small differential detuning also offsets the selection bias from an imperfect MMI. Time-domain circuit simulations over repeated power cycles show that an uncorrected mismatch locks the outcome to one ring, an MMI splitting imbalance biases it, and PS5 tuning or a small compensating detuning restores a near-even split (Fig.~\ref{fig:imperfect}). A further non-ideality is backscattering, which splits the ring resonances~\cite{li2016backscattering}; we screened circuits by low-power spectroscopy and selected a device without resolved splitting.

\begin{figure}[!htb]
  \centering
  \includegraphics[width=\textwidth]{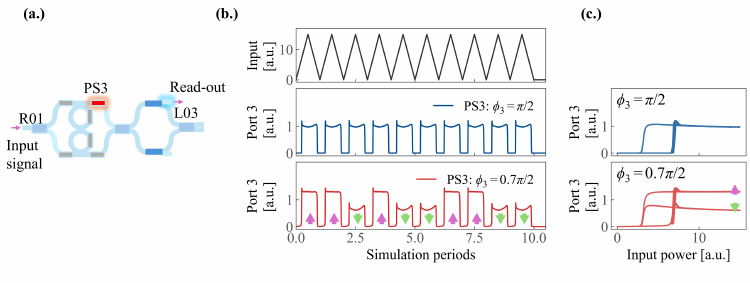}
  \caption{
    Time-domain simulation of the readout configuration with $\delta=-3.5$ and $K=-1$. All time series were generated with the same random seed $1234$ and wiener noise coefficient $0.02$.
    (a)~Circuit schematic of the coupled rings and the output interferometer, with PS3 highlighted as the readout phase control.
    (b)~Time evolution of the input power (top) and the port-3 output power (middle and bottom). The middle trace is the orthogonal projection at $\phi_3=\pi/2$, which gives near-zero output before symmetry breaking and the same output power for both localized states. The bottom trace is the oblique projection at $\phi_3=0.7\pi/2$, where the two localized states give distinct power levels, marked by colored arrows.
    (c)~Port-3 output power versus input power along the simulated ramps. The two state branches overlap under the orthogonal projection (top) and separate under the oblique projection (bottom), with the same arrows as in (b) marking the two branches.
  }
  \label{fig:readout-simu}
\end{figure}

\paragraph{Readout configuration.}\label{sec:readout}
PS3--PS4 pair sets which combination of the two ring fields reaches output port~3. At $\phi_3=\pi/2$ ($\phi_4=0$ as default), port~3 projects onto the S mode, orthogonal to the excited AS mode, so $P_3\propto|a_{\mathrm S}|^2=|a_1-a_2|^2/2$. The ring contributions cancel in the symmetry-preserving state, and the output rises from near zero after symmetry breaking. Exchanging the two localized states reverses the sign of the S-mode field and leaves its power unchanged under the orthogonal projection. Offsetting PS3 from $\pi/2$ gives an oblique projection that mixes the S and AS fields. The interference cross term in the output power changes sign when the two localized states are exchanged, giving two distinguishable power levels that can be read out by intensity alone (Fig.~\ref{fig:readout-simu}).

\section{Experimental results}
\label{sec:experiment}
We recorded the linear transmission spectra of the fabricated six-pair circuit at a laser power of $-10\,\mathrm{dBm}$. The two pairs used for the SSB measurements had resonance midpoints of $1548.364$ and $1549.718\,\mathrm{nm}$, loaded quality factors of approximately $10{,}832$ and $9{,}748$, field-amplitude lifetimes of $17.812$ and $16.044\,\mathrm{ps}$, and normalized coupling magnitudes $|K|$ of approximately $6.787$ and $6.074$, respectively (Table~\ref{tab:appendix-pair-extraction}). Slow power sweeps showed a continuous SSB onset at approximately $2.1\,\mathrm{mW}$ on-chip input power (Table~\ref{tab:ssb_comparison}). In the binary switching experiment on pair~1, cycling the input power across the SSB onset gave access to both symmetry-broken states, which appeared as distinct output levels (Fig.~\ref{fig:binary_level}a).

\subsection{Symmetry breaking in coupled rings}
Each phase-shifter pair supports push--pull operation. In the experiments, we tune PS1, PS3, and PS5 by default. When the required tuning exceeds the range of a default shifter, we also adjust its partner (PS2, PS4, or PS6, respectively). The workflow has three stages.

\begin{enumerate}
    \item \textbf{Automatic phase-shifter calibration:} We scan PS1 and PS5 while recording low-power spectra. The routine extracts the depths $D_{\mathrm S}$ and $D_{\mathrm{AS}}$ of the S and AS resonances and minimizes $D_{\mathrm S}/D_{\mathrm{AS}}$ while retaining an AS dip. With AS excitation selected, scanning PS3 for the port-3 power minimum sets the orthogonal projection.
    \item \textbf{Steady-state power sweep:} We slowly sweep the input power across the transition (32~s per ramp, 64~s per up--down cycle). The ramp duration is much longer than the microsecond-scale thermal relaxation reported for silicon microrings~\cite{van2012simplified}, placing the sweeps in the quasi-static regime. We record the input--output relationship to see the transition from the symmetry-preserving state to the symmetry-broken state and to extract the SSB threshold power.
    \item \textbf{Repeated state selection:} We shift PS3 away from its calibrated value to set an oblique projection and repeatedly ramp the power from below to above the onset, recording the selected output level.
\end{enumerate}

\subsubsection{Symmetry-breaking steady-state measurements}
\label{sec:steady-state}
\begin{figure}[!htb]
  \centering
  \includegraphics[width=0.85\textwidth]{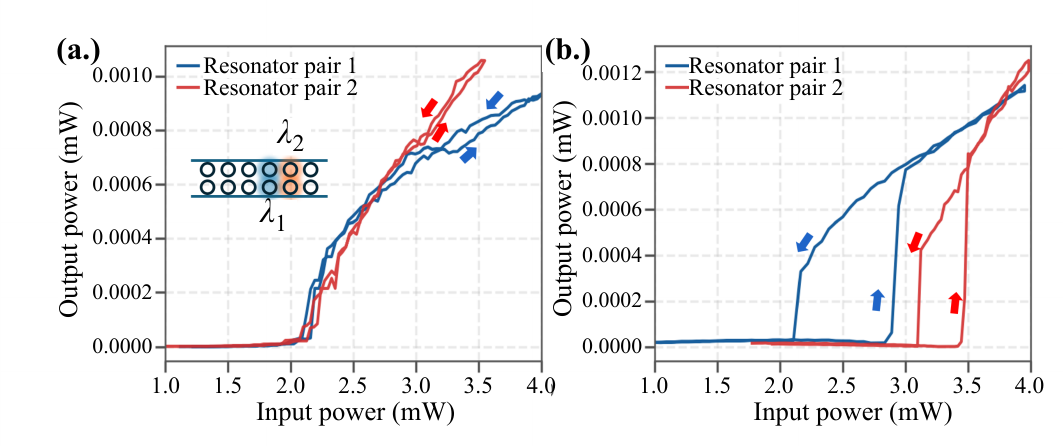}
  \caption{Experimental slow-sweep thermo-optic response during forward and backward on-chip input-power sweeps (arrows) for two coupled-resonator pairs within the same circuit: resonator pair~1 (blue) and resonator pair~2 (red). The inset in (a) schematically highlights the two wavelength-addressed resonator pairs used in the measurements, labelled $\lambda_1$ and $\lambda_2$. (a) Continuous response with a minimum measured onset of approximately $2.1\,\mathrm{mW}$ for both pairs. The small offset between the forward and backward traces is consistent with thermal lag or slow detuning drift. (b) Discontinuous, hysteretic response. The upward-sweep switching threshold is approximately $2.8\,\mathrm{mW}$ for pair~1 and $3.5\,\mathrm{mW}$ for pair~2. Pair~1 is measured at laser wavelengths of $1548.85\,\mathrm{nm}$ in (a) and $1548.89\,\mathrm{nm}$ in (b); pair~2 is measured at $1550.33\,\mathrm{nm}$ in (a) and $1550.36\,\mathrm{nm}$ in (b).}
  \label{fig:SB_ss}
\end{figure}

We measured two wavelength-addressed pairs sequentially through the shared buses using identical phase-shifter settings. With the orthogonal projection, the port-3 output at the shorter laser wavelength of each pair rose continuously from an on-chip input power of approximately $2.1\,\mathrm{mW}$ (Fig.~\ref{fig:SB_ss}a). At the longer wavelength the output jumped and showed hysteresis, with upward switching at approximately $2.8\,\mathrm{mW}$ for pair~1 and $3.5\,\mathrm{mW}$ for pair~2 (Fig.~\ref{fig:SB_ss}b), consistent with the fold structure of Fig.~\ref{fig:p_delta_kappa}c.

The power-scale transfer from the isolated reference rings accounts for the measured linewidths and assumes equal loading factors and equal thermo-optic resonance shifts per unit stored energy in the reference rings and the coupled pairs (Appendix~\ref{app:parameter-extraction}). With this calibration and the extracted couplings, the minimum first-pitchfork power of the thermal-only model is $2.48$ and $5.67\,\mathrm{mW}$ for pairs~1 and 2. The differences between these predicted powers and the measured onsets may reflect uncertainties in the extracted parameters, particularly the loading factors and thermo-optic response assumed for the coupled pairs in the power calibration (Appendix~\ref{app:parameter-extraction}).

\subsubsection{Access to both symmetry-broken states under binary power modulation}

\begin{figure}[!htb]
  \centering
  \includegraphics[width=\textwidth]{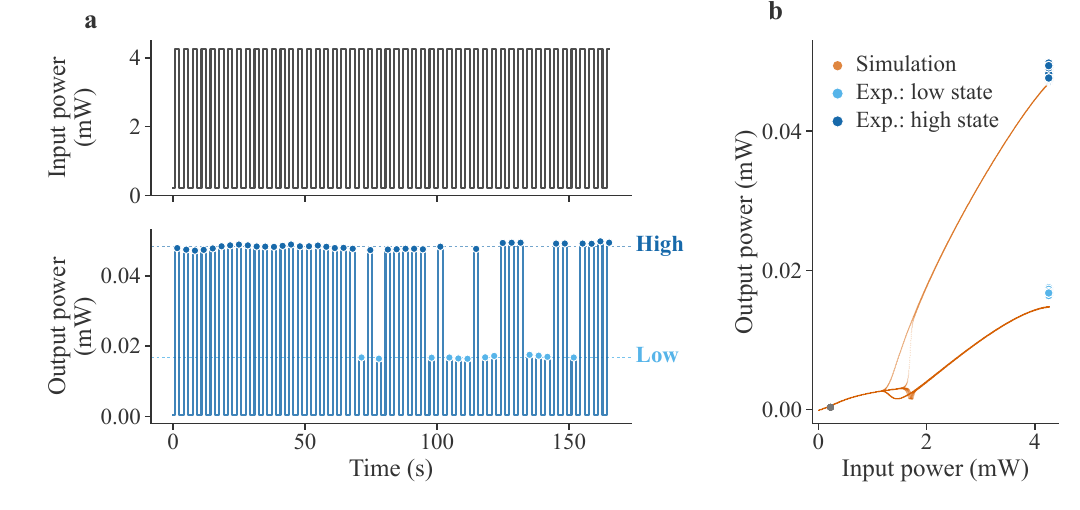}
  \caption{Access to both symmetry-broken states at \(1548.85\,\mathrm{nm}\) (pair 1). (a) Total on-chip input power (top) and measured port-3 output power (bottom) over all 50 low--high input cycles in one acquisition. Markers identify the high-input output sample in each cycle. Dashed lines show the full-record medians of the low and high output levels (\(0.0167\) and \(0.0483\,\mathrm{mW}\)). Step lines connect discrete samples. The cycle period was \(3.34\,\mathrm{s}\). (b) Measured input--output samples from all 50 cycles and a representative simulation rescaled for qualitative comparison.}
  \label{fig:binary_level}
\end{figure}

To demonstrate binary state switching, we keep the circuit alignment of Sec.~\ref{sec:steady-state} and bias PS3 away from the orthogonal projection so that the two symmetry-broken states give distinguishable output power levels (oblique projection). We then cycled the on-chip input power on pair~1 between approximately $0.224$ and $4.25\,\mathrm{mW}$. The high level lies above the onset. The low level is intended to reset the system to the symmetric state before the next excitation cycle. With the oblique projection, the high-input outputs at port~3 form two well-separated clusters with median powers of $0.0167$ and $0.0483\,\mathrm{mW}$ (Fig.~\ref{fig:binary_level}a). These levels show that both symmetry-broken states can be accessed and distinguished by intensity alone. Over 50 cycles, the high-output state occurred 38 times and the low-output state 12 times, with the first low-output event at cycle 22. The change in state occupancy is consistent with a time-dependent residual asymmetry; its possible cause and the proposed mitigation are discussed in Sec.~\ref{sec:discussion}. The model reproduces the two-branch response and demonstrates how a small differential detuning can bias state selection (Fig.~\ref{fig:binary_level}b).

\section{Discussion and conclusion}
\label{sec:discussion}
We demonstrated programmable spatial symmetry breaking in a silicon circuit of directly coupled microrings. Automatic phase-shifter calibration configures excitation, imbalance compensation, resonance alignment, and intensity-only readout of the two localized states. The minimum measured onset of approximately $2.1\,\mathrm{mW}$ is the lowest among the integrated-ring examples in Table~\ref{tab:ssb_comparison}, including the feedback architecture of~\cite{tezak2019integrated,rah2024demonstration}. Two wavelength-separated pairs showed continuous and hysteretic responses, and repeated excursions across the onset produced two distinguishable output levels. The thermal-only model reproduces both sweep topologies qualitatively. 

Thermal drift can bias the initial state when it shifts the two ring resonances unequally, since the two fabricated rings may differ in their thermal response. For random-number generation, active stabilization of the operating point using the ring heaters, together with a reproducible reset, could enable longer acquisitions to characterize state-selection probabilities, temporal correlations, and entropy. The feedback algorithm should account for the nonlinear response and branch switching while avoiding heater-induced differential detuning that systematically favors either state. Architectures robust to asymmetry could further reduce sensitivity to drift~\cite{coen2024nonlinear}, and improved fabrication or tunable reflectors could reduce backscattering~\cite{li2017fundamental}.

The achievable thermo-optic repetition rate will depend on how quickly the rings settle at high power and reset at low power. Future work will measure the thermal relaxation of the rings, recalibrate the operating point under modulated drive, and use faster input-power modulation with time-resolved readout to test whether modulation approaching the MHz range supports reproducible state selection and reset. Beyond the thermo-optic regime, free-carrier dispersion could enable sub-GHz to GHz switching, depending on the carrier lifetime and the loaded quality factor. However, coupled carrier--thermal dynamics can induce self-pulsation instead of symmetry breaking from a stable fixed-point branch~\cite{van2012simplified}, so this route will require careful control of the operating conditions. Kerr-dominated self-phase modulation offers another route to faster operation. Both faster regimes will call for revised modulation schedules and ring designs that favor the desired nonlinearity through optimized cavity loss and coupling.

Wavelength multiplexing offers a route to parallel binary-state generation and increased aggregate throughput, with inter-channel crosstalk and statistical independence as key considerations for future implementations. For Ising computing, an interacting network additionally needs programmable node biases and an inter-node coupling matrix~\cite{tezak2019integrated,shi2024enhancing,wu2025monolithically,lan2024integrated}, and signal-controlled switching and latching would need a calibrated signal input and measured contrast, switching energy, and retention. In summary, the demonstrated low-power, wavelength-addressable SSB circuit combines programmable excitation, imbalance compensation, and intensity-only state discrimination, providing a building block for scalable probabilistic photonic computing and nonlinear optical signal processing.

\FloatBarrier
\appendix
\numberwithin{equation}{section}
\numberwithin{table}{section}

\section{Model and pitchfork thresholds}
\label{app:model-onset}

 \paragraph{Steady-state equations.}
At steady state, Eq.~\eqref{eq:Theta_dot} gives $\Theta_j=A_j=|a_j|^2$, and Eq.~\eqref{eq:a_dot} becomes
\begin{equation}
[1+i(\delta+A_j)]a_j-iKa_{j'}=i\sqrt p,\qquad j'\neq j.
\end{equation}
The symmetric branch $a_1=a_2$, $A_1=A_2=A$ gives the relation $p=A[1+(\delta_++A)^2]$ of the main text.

\paragraph{Asymmetric branch and pitchfork.}
Subtracting the two equations cancels $\sqrt p$ and gives $[1+i(\delta_-+A_1)]a_1=[1+i(\delta_-+A_2)]a_2$, with $\delta_-=\delta+K$. Taking the squared modulus of each side gives $A_1[1+(\delta_-+A_1)^2]=A_2[1+(\delta_-+A_2)^2]$. Writing $A_{1,2}=\bar A\pm x$, the difference factorizes as
\begin{equation}
(A_1-A_2)\bigl[x^2+g(\bar A)\bigr]=0,\qquad g(A)=3A^2+4\delta_- A+1+\delta_-^2.
\end{equation}
The asymmetric branches meet the symmetric branch at $g(A)=0$, yielding two distinct positive roots $A_\pm=(-2\delta_-\pm\sqrt{\delta_-^2-3})/3$ for $\delta_-<-\sqrt3$. The lower-energy root $A_-$ gives Eq.~\eqref{eq:p_pf_curve} and is accessible from zero power along a stable, increasing segment of $p(A)$.

\paragraph{Minimum first-pitchfork power.}
On the first-pitchfork curve, $h=\delta_-+A_-\le-1/\sqrt3$, $A_-=-(1+h^2)/(2h)$ and $\delta_-=(3h+h^{-1})/2$, giving
\begin{equation}
p_{\mathrm{PF}}(h,K)=-\frac{(1+h^2)\left[1+(h-2K)^2\right]}{2h}.
\end{equation}
The minimum lies at the endpoint $h=-1/\sqrt3$ or a physical root of $3h^4-8Kh^3+(4K^2+2)h^2-(4K^2+1)=0$, from $dp_{\mathrm{PF}}/dh=0$. For Table~\ref{tab:appendix-pair-extraction}, the most negative root $h_\star$ gives $p_{\min}=p_{\mathrm{PF}}(h_\star,K)$ and $\delta_{\mathrm{opt}}=(3h_\star+h_\star^{-1})/2-K$. At $K=0$, the endpoint gives the single-ring cusp, $p_{\rm cusp}=8\sqrt3/9$.

\section{Parameter extraction and model--experiment comparison}
\label{app:parameter-extraction}

\paragraph{Power reference plane.}
With $P_L$ the laser-output setting, $P_{\mathrm{chip}}[\mathrm{mW}]=10^{(P_L[\mathrm{dBm}]-6.5)/10}$. The $6.5\,\mathrm{dB}$ correction is the grating-coupler loss measured on a straight test waveguide on the same die. At the reported onset each ideal balanced arm receives $\approx1.05\,\mathrm{mW}$.

\paragraph{Lifetime and coupling.}
Dips of the L02R01 spectrum are fitted in linear power with a sloping background and absorptive/dispersive pole components; the longer-wavelength pole of each pair sets $\tau_{\rm ph}=2Q/\omega_{\rm fit}$. The coupling follows from the avoided crossing tracked across 20 phase-shifter settings,
\begin{equation}
|K|=\tfrac12\Delta\omega_{\rm split}\,\tau_{\rm ph},\qquad \Delta\omega_{\rm split}=2\pi c\,|\lambda_+^{-1}-\lambda_-^{-1}|.
\end{equation}
Pair~1 has an interior minimum separation; the closest sampled separation of pair~2 lies on the scan boundary, so its $|K|$ is an upper estimate.
The loaded linewidth determines the total decay rate, while
the loading factor $k_j$ depends on the relative contributions
of intrinsic loss and bus--ring coupling.

\begin{table}[!htbp]
\centering\small
\renewcommand{\arraystretch}{1.15}
\caption{Pair-specific extraction. Physical powers use the reference-ring calibration corrected for the measured loaded linewidths, with equal loading and thermal response.}
\label{tab:appendix-pair-extraction}
\begin{tabular}{lcc}
\toprule
Quantity & Pair 1 & Pair 2 \\
\midrule
Normalization pole $\lambda_{\rm fit}$ & $1548.731\,\mathrm{nm}$ & $1550.195\,\mathrm{nm}$\\
Loaded FWHM & $143\,\mathrm{pm}$ & $159\,\mathrm{pm}$\\
$Q_{\rm loaded}$ & $10{,}830$ & $9{,}750$\\
Field lifetime $\tau_{\rm ph}$ & $17.812\,\mathrm{ps}$ & $16.044\,\mathrm{ps}$\\
Full sampled splitting & $0.9700\,\mathrm{nm}$ & $0.9653\,\mathrm{nm}$\\
Normalized coupling $|K|$ & $6.787$ & $6.074$\\
Optimal local-PF detuning $\delta_{\rm opt}$ & $-13.56$ & $-12.13$\\
Minimum normalized local PF $p_{\min}$ & $6.82$ & $6.10$\\
Physical local PF & $2.48\,\mathrm{mW}$ & $5.67\,\mathrm{mW}$\\
\bottomrule
\end{tabular}
\end{table}

\paragraph{Reference-ring power scale.}
Uncoupled all-pass rings 3 and 4 were ramped at twelve detunings, and a joint steady-state fit of their fold pairs locates the cusp. For an isolated thermal ring the cusp is at $\delta=-\sqrt3$, so
\begin{equation}
P_{0,\mathrm{ref}}^{\mathrm{th}}=\frac{2P_{\mathrm{cusp,ref}}}{(1+k_{\mathrm{ref}})p_{\mathrm{cusp}}},
\end{equation}
with loading from the extinction $T_{\min}=[(k-1)/(k+1)]^2$ (under-coupled, $k_3=2.76$, $k_4=1.59$). The cusp bus powers are $0.48\pm0.03$ and $0.83\pm0.05\,\mathrm{mW}$, giving $P_0^{\rm th}=0.166$ and $0.414\,\mathrm{mW}$.

Let $\alpha_j=|\partial\omega_{r,j}/\partial U_j|$ be the magnitude of the steady-state thermo-optic shift in resonance angular frequency per unit stored energy $U_j$, for either ring in pair~$j$ under the identical-ring model. At steady state the normalization gives $\Theta_j=\alpha_j\tau_{\mathrm{ph},j}U_j=U_j/(P_{0,j}^{\mathrm{th}}\tau_{\mathrm{ph},j})$, so
\begin{equation}
P_{0,j}^{\mathrm{th}}=\frac{1}{\alpha_j\tau_{\mathrm{ph},j}^{2}}.
\end{equation}
Since the physical input power scale is $(1+k)P_0^{\mathrm{th}}$, the reference-to-pair transfer factor is
\begin{equation}
\boxed{
\frac{(1+k_j)P_{0,j}^{\mathrm{th}}}{(1+k_{\mathrm{ref}})P_{0,\mathrm{ref}}^{\mathrm{th}}}
=
\frac{1+k_j}{1+k_{\mathrm{ref}}}
\left(\frac{\tau_{\mathrm{ph,ref}}}{\tau_{\mathrm{ph},j}}\right)^2
\frac{\alpha_{\mathrm{ref}}}{\alpha_j}
}.
\end{equation}

\paragraph{Comparison with the measured thresholds.}
The physical-power estimates use the measured loaded linewidths and assume equal loading factors ($k_j=k_{\mathrm{ref}}$) and equal thermo-optic shifts per unit stored energy ($\alpha_j=\alpha_{\mathrm{ref}}$). Minimizing the first-pitchfork power over detuning gives $p_{\min}=6.82$ ($\delta=-13.56$) and $6.10$ ($\delta=-12.13$), or $2.48$ and $5.67\,\mathrm{mW}$, respectively (Table~\ref{tab:appendix-pair-extraction}). These powers are $1.2$ and $2.7$ times the measured threshold of approximately $2.1\,\mathrm{mW}$.

\paragraph{Uncertainties.}
Varying the fit window gives $|K|=6.243$--$6.986$ and $5.612$--$6.088$. The reference-cusp resolutions are $4.8\%$ and $5.5\%$. Loaded linewidths of $92$--$210\,\mathrm{pm}$ across the same-die all-pass rings imply a power-scale range of roughly $7\,\mathrm{dB}$ through quadratic linewidth scaling. The principal limits are the $6.5\,\mathrm{dB}$ loss correction without pair-resolved calibration and the unknown pair loading and thermal response. The Meerstetter TEC-1091 controller gave a one-hour temperature-sensor standard deviation of $0.62\,\mathrm{mK}$.

\FloatBarrier
\section*{Funding}
Research Foundation -- Flanders (FWO) and Fonds de la Recherche Scientifique (F.R.S.-FNRS), Excellence of Science (EOS) programme, \emph{Photonic Ising Machines} (40007536).

\section*{Disclosures}
The authors declare no conflicts of interest.

\section*{Data availability}
The data underlying the results presented in this paper are available from the authors upon reasonable request.

\bibliographystyle{unsrtnat}
\bibliography{Bib,literature_revision_refs}

\end{document}